%% file: arxiv.tex
\documentclass[11pt,a4paper]{article}
\usepackage[T1]{fontenc}
\usepackage{lmodern}
\usepackage[margin=1in]{geometry}
\usepackage{amsmath,amssymb,amsthm}
\usepackage{mathtools}
\usepackage{microtype}
\usepackage{xurl}
\usepackage[colorlinks=true,linkcolor=blue!50!black,citecolor=blue!50!black,urlcolor=blue!50!black]{hyperref}
\usepackage{xcolor}
\usepackage{tikz}
\usetikzlibrary{positioning}
\theoremstyle{plain}
\newtheorem{theorem}{Theorem}
\newtheorem{lemma}[theorem]{Lemma}
\newtheorem{proposition}[theorem]{Proposition}

\newcommand{\E}{\mathbb{E}}
\newcommand{\eps}{\varepsilon}

\newcommand{\Tr}{\operatorname{Tr}}

\newcommand{\ket}[1]{\lvert #1\rangle}
\newcommand{\bra}[1]{\langle #1\rvert}

\newcommand{\AIresponsible}{Markus Baumann}

\title{The Limits of Quantum Information Reuse: Tight Direct Sums for Hidden Matching}
\author{Markus Baumann\\[2pt]
  \normalsize Ludwig-Maximilians-Universit\"at M\"unchen, Munich, Germany}
\date{}

\hypersetup{
  pdftitle={The Limits of Quantum Information Reuse: Tight Direct Sums for Hidden Matching},
  pdfauthor={Markus Baumann},
  pdfkeywords={quantum communication complexity, Hidden Matching, direct sum, strong direct product, matrix Fourier analysis}}

\begin{document}
\maketitle
\input{sections/abstract}
\clearpage
\input{sections/introduction}
\input{sections/related-work}
\input{sections/main-results}
\input{sections/background}
\input{sections/collective-decoding}
\input{sections/methodology}
\input{sections/star-tools}
\input{sections/many-edges}
\input{sections/evaluation}
\input{sections/accuracy-law}
\input{sections/conclusion}
\input{sections/ai-methodology}
\appendix
\section{Technical proofs}\label{app:proofs}
\input{sections/technical-proofs}
\bibliography{references}
\end{document}

%% file: sections/abstract.tex
\begin{abstract}
Quantum messages can be exponentially shorter than classical ones, as in Hidden Matching. Alice holds $N$ bits, and Bob holds a \emph{matching}: a split of the $N$ positions into pairs. Alice sends one message without seeing the matching, and Bob must name one pair and say whether its bits are equal. About $\log N$ qubits suffice, while classical messages without shared entanglement need about $\sqrt{N}$ bits.

But a quantum message is used up when it is read. What if Bob must answer $k$ matchings from one message? Earlier work showed that the cost grows at least like $\sqrt{k}$ and asked whether it grows like $k\log N$.

We answer yes, as long as $k$ stays somewhat below $\sqrt{N}$: any fixed average accuracy above one half costs order $k\log N$ qubits, even with shared entanglement. One message cannot do the work of many. Reuse helps only near random guessing, where the cost falls with the square of Bob's advantage, and this is optimal up to logarithmic factors.
\end{abstract}

%% file: sections/introduction.tex
\section{Introduction}\label{sec:introduction}
Quantum messages can be exponentially shorter than classical ones, as in Hidden Matching~\cite{BYJK08}. Alice holds a string of $N$ bits, and Bob holds a \emph{matching}: a split of the $N$ positions into pairs. Alice sends Bob one message without seeing his matching. Bob must then name one of his pairs and give a \emph{verdict}: whether its two bits are equal. For example, if Alice holds $0100$ and Bob the pairs $\{0,1\}$ and $\{2,3\}$, numbering positions from $0$, he can answer ``$\{0,1\}$, different'' or ``$\{2,3\}$, equal''. A quantum message of about $\log N$ qubits lets Bob answer correctly with certainty. Classical messages need about $\sqrt N$ bits for any fixed accuracy above one half, unless Alice and Bob share entanglement~\cite{BYJK08}.

A quantum message cannot be copied, and Bob's measurement uses it up. What if Bob must answer $k$ matchings from one message? This is Multiple Hidden Matching~\cite{GJM25}. A separate message for each matching costs about $k\log N$ qubits. Can one shared message do better? If not, a \emph{direct sum} holds: $k$ matchings cost $k$ times as much as one.

Some sharing does work. One message of about $\log N$ qubits lets Bob answer nine matchings, each correctly with probability two thirds (Proposition~\ref{prop:collective}). Six answers are right on average, but all nine only with probability $1/64$. Gilboa, Jain and McClean~\cite{GJM25} showed that a fixed average accuracy above one half costs at least order $\sqrt k$ qubits, and asked whether it costs order $\log N$ qubits per matching. Voronova~\cite{Voronova26} proved linear bounds without shared entanglement when all answers must be right or the matchings arrive one at a time.

\subparagraph*{Our results.}
We answer this question: sharing saves at most a constant factor. Suppose Bob must be right with a fixed probability above one half on average, and $k\le N^{1/2-\eps}$ for a fixed $\eps$ between $0$ and $1/2$, so $k$ stays somewhat below $\sqrt N$. Then, for large $N$, the cost is
\[
                         \Theta(k\log N)\quad\text{qubits,}
\]
the same order as separate messages, even with shared entanglement (Theorem~\ref{thm:law}).

Sharing helps only when Bob needs a small advantage over random guessing. Halving his advantage lets four times as many matchings share one message, so the cost falls with its square. Our lower bound shows that this is optimal up to logarithmic factors, as long as the advantage is not tiny and there are enough matchings to fill one shared message.

The same method shows that getting every answer right with probability two thirds costs at least order $\sqrt N$ qubits once $k$ reaches order $\sqrt N$ (Theorem~\ref{thm:joint}). Reporting $m$ different pairs from one matching costs order $m\log(N/m)$ qubits (Theorem~\ref{thm:many-edges}). Near $k=\sqrt N$ the direct sum ends: order $\sqrt N$ classical bits serve any number of matchings at fixed accuracy (Section~\ref{sec:limits}).

\begin{figure}[b]
\centering
\begin{tikzpicture}[x=1.15cm,y=0.85cm,
  vin/.style={circle,draw,fill=black,inner sep=1.7pt},
  vout/.style={circle,draw,fill=white,inner sep=1.7pt},
  ea/.style={thick}, eb/.style={thick,dashed}, ec/.style={thick,dotted}, ed/.style={thick,dash dot}]
\begin{scope}
  \node[vin] (a1) at (0,0) {}; \node[vin] (a2) at (0,1) {};
  \node[vin] (b1) at (0.7,0) {}; \node[vin] (b2) at (0.7,1) {};
  \node[vin] (c1) at (1.4,0) {}; \node[vin] (c2) at (1.4,1) {};
  \draw[ea] (a1)--(a2); \draw[eb] (b1)--(b2); \draw[ec] (c1)--(c2);
  \node at (0.7,-0.45) {\footnotesize(a) disjoint};
\end{scope}
\begin{scope}[xshift=3.3cm]
  \node[vout] (t1) at (0,0) {}; \node[vout] (t2) at (1.3,0) {}; \node[vout] (t3) at (0.65,1) {};
  \draw[ea] (t1)--(t2); \draw[eb] (t2)--(t3); \draw[ec] (t3)--(t1);
  \node at (0.65,-0.45) {\footnotesize(b) triangle};
\end{scope}
\begin{scope}[xshift=6.6cm]
  \node[vin] (s0) at (0.7,0.5) {};
  \node[vin] (s1) at (0,1) {}; \node[vin] (s2) at (1.4,1) {}; \node[vin] (s3) at (0,0) {}; \node[vout,draw=gray] (s4) at (1.4,0) {};
  \draw[ea] (s0)--(s1); \draw[eb] (s0)--(s2); \draw[ec] (s0)--(s3); \draw[ed,gray] (s0)--(s4);
  \node at (0.7,-0.45) {\footnotesize(c) star, odd};
\end{scope}
\begin{scope}[xshift=9.9cm]
  \node[vout] (r0) at (0.7,0.5) {};
  \node[vin] (r1) at (0,1) {}; \node[vin] (r2) at (1.4,1) {}; \node[vout,draw=gray] (r3) at (0,0) {}; \node[vout,draw=gray] (r4) at (1.4,0) {};
  \draw[ea] (r0)--(r1); \draw[eb] (r0)--(r2); \draw[ec,gray] (r0)--(r3); \draw[ed,gray] (r0)--(r4);
  \node at (0.7,-0.45) {\footnotesize(d) star, even};
\end{scope}
\end{tikzpicture}
\caption{Adding the true parities on the black edges leaves the parity on the filled vertices. Line styles distinguish matchings; gray edges are omitted. A vertex on two selected edges cancels, as do all three in a triangle. In a star every selected leaf survives, and the center survives exactly when an odd number of edges is selected.}
\label{fig:cancel}
\end{figure}
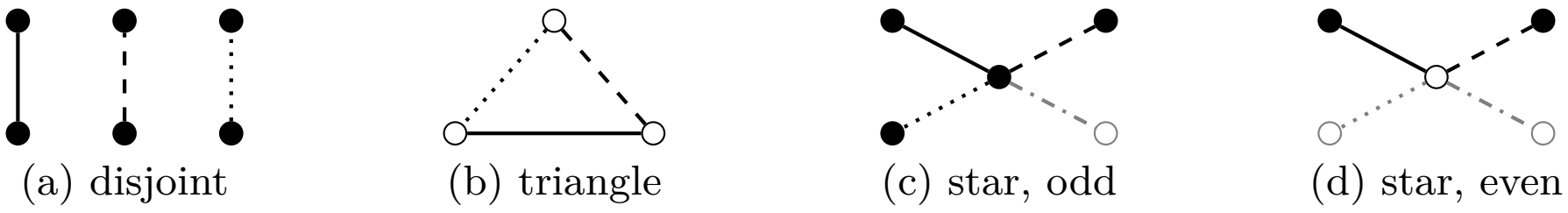
\subparagraph*{Our method.}
A \emph{parity} says whether a set of positions holds an odd number of ones; a verdict is the parity of a pair. Bob may choose which pair to report after reading the message, but only among those his matchings offer, and a random matching offers any particular pair only rarely. Our basic tool shows that a short message cannot help Bob predict the parity of a set that his matchings rarely offer (Lemma~\ref{lem:dimension}).

A single answer covers only two positions, so we combine answers. Adding verdicts modulo two cancels each position that appears twice and gives the parity of the rest (Figure~\ref{fig:cancel}). But some combinations cancel every position, and Bob's errors can be correlated, so that good answers combine into a useless one: in the nine-matching example, any three specified verdicts combine into a fair coin flip. We group the reported pairs into stars around shared positions, where only the center cancels, and find combinations that keep many positions and enough accuracy.

Every section says first what it shows and uses, so that it can be read on its own.

%% file: sections/related-work.tex
\subparagraph*{Further related work.}
Random access codes ask for a prescribed bit~\cite{Nay99}, and usual direct sums give Alice a separate input per instance~\cite{JKN08,JRS08,Sherstov12,JK21}. Here Bob chooses pairs from one string. Related bounds use hypercontractivity~\cite{BARW08,GKKRW08}; our parity bound rests on Parseval's identity for matrix-valued functions~\cite{BARW08} and Cauchy--Schwarz. The batch measurement is related to quantum retrieval games~\cite{Gav12,AKL16,AA17,PYJLC12}. Our entropy proof builds on~\cite{GJM25,Voronova26} and our sampling protocol on~\cite{GJM25}.

%% file: sections/main-results.tex
\section{Model and results}\label{sec:results}
\subparagraph*{The problem.}
Alice holds a string $x$ of $N$ bits, with $N$ even. Bob holds $k$ \emph{queries} $Y=(M_1,\ldots,M_k)$. Each query is a perfect matching: a split of the $N$ positions into $N/2$ pairs. Alice sends Bob one message of $q$ qubits, and Bob does not reply. Bob's output $O$ then gives one \emph{answer} per query $j$: a pair $e_j$ of $M_j$ and a \emph{verdict} $b_j$ on its two bits, $0$ for ``equal'' and $1$ for ``different''. Shared random bits (\emph{public coins}) and any finite shared entanglement, fixed before the inputs (\emph{prior} entanglement), are free. Logarithms are binary except $\ln$.

Extending the introduction's example, let $x=0100$, $M_1=\{\{0,1\},\{2,3\}\}$ and $M_2=\{\{0,2\},\{1,3\}\}$. If Bob answers ``$\{0,1\}$, different'' and ``$\{1,3\}$, equal'', the first verdict is right and the second wrong, since $x_1=1$ and $x_3=0$. Our proofs view reported pairs as a graph, with positions as \emph{vertices} and pairs as \emph{edges}; here the reported edges share vertex~$1$.

\subparagraph*{Measuring success.}
The \emph{sign} $\sigma_j$ of answer $j$ is $+1$ if its verdict is correct and $-1$ if not. The \emph{score} of a set of answers is the sum of their signs; in the example it is $1-1=0$. A protocol has \emph{bias} at least $\beta$ if the expected score of all $k$ answers is at least $\beta k$, that is, if on average at least a fraction $(1+\beta)/2$ of them is correct. So $\beta$ measures Bob's advantage over guessing ($0$ is guessing, $1$ always right). The \emph{joint success} is the chance that all are right.

\subparagraph*{Random inputs.}
Our upper bounds hold on every input, our lower bounds already for random inputs. Then $x$ is uniform and independent of $Y$, and the matchings are uniform, drawn independently or without replacement. When $N$ is a power of two, they may instead be \emph{XOR shifts}: a nonzero label $a$ pairs each position $u$ with $u\oplus a$, and the labels are drawn in the same two ways. The example uses labels $1$ and $2$. We call these four distributions the \emph{hard distributions}. In each, a query contains any fixed pair with probability $1/(N-1)$. Bob may choose his pairs after reading the message and may correlate his verdicts.

\subparagraph*{Results.}
Theorem~\ref{thm:law} has three parts, proved in Sections~\ref{sec:model} and~\ref{sec:law}. Part~(a) is a batching protocol: one message serves about $\beta^{-2}$ queries. Part~(b) says that for $k$ somewhat below $\sqrt N$ no protocol beats it by more than logarithmic factors. Part~(c) is the consequence at fixed bias: $\Theta(k\log N)$ qubits, the cost of separate messages.
\begin{theorem}[Average accuracy]\label{thm:law}
Let $0<\beta\le1$. \par(a)~Without entanglement, $(2\beta^2k+1)\lceil\log N\rceil$ qubits suffice on every input and all matchings. Each individual answer is correct with probability at least $(1+\beta)/2$.
\par(b)~There is an absolute constant $c_0>0$ such that, if $0<\eps<1/2$, $k\le N^{1/2-\eps}$ and $\beta\ge8N^{-\eps/2}$, then every protocol with bias at least $\beta$ under a hard distribution uses $q\ge c_0\eps^3\beta^2k\log N/\log^6(4/(\eps\beta))$ qubits, even with prior entanglement.
\par(c)~Hence bias $\beta$ costs $\Theta(k\log N)$ qubits for fixed $\eps$ and $\beta$, large $N$ and $1\le k\le N^{1/2-\eps}$.
\end{theorem}
If every answer must be right, sharing helps even less (Theorem~\ref{thm:joint}, Section~\ref{sec:joint}): for $k$ of order $\sqrt N$, joint success two thirds costs at least order $\sqrt N$ qubits, and a small fraction of $k\log N$ qubits leaves a joint success exponentially small in $k$, a \emph{strong direct product} bound.
\begin{theorem}[Joint success]\label{thm:joint}\label{thm:sdp}
Let $p$ be the joint success under a hard distribution, allowing prior entanglement.
\par(a)~If $p\ge2/3$ and $2ek^2\le N-1$, then $q\ge(k/12)\log((N-1)/(2ek^2))-\log 3$. In particular, $p\ge2/3$ requires $\Omega(\sqrt N)$ qubits for $k\ge\lfloor0.3\sqrt N\rfloor$ and large $N$.
\par(b)~For $0<\eps<1/2$, $1\le k\le N^{1/2-\eps}$ and $N$ sufficiently large in terms of $\eps$, if $q\le(\eps^2/1024)k\log N$, then $p\le e^{-\eps^3k/2^{19}}$.
\end{theorem}
Finally, Bob may report $m$ different pairs of one perfect matching $M$ with verdicts, all correct with probability at least two thirds (\emph{joint version}) or at least $2m/3$ correct in expectation (\emph{average version}). Theorem~\ref{thm:many-edges} (Section~\ref{sec:many-edges}) improves a linear bound~\cite{GJM25}: each pair costs about $\log(N/m)$ qubits.
\begin{theorem}[Several pairs from one matching]\label{thm:many-edges}
Let $N\ge2$ be even and $1\le m\le N/2$. With or without prior entanglement, and for the joint or the average version, the worst-case communication cost is $\Theta(m\log(N/m))$. The lower bound holds even for the average version when $x$ and $M$ are uniform and $x$, $M$ and the public coins are independent.
\end{theorem}

%% file: sections/background.tex
\section{One message, many answers}\label{sec:model}
This section proves Theorem~\ref{thm:law}(a) from the model of Section~\ref{sec:results}. In short: one quantum state of $\lceil\log N\rceil$ qubits answers one query exactly, or $g$ queries with bias $1/\sqrt g$ each. Batches of about $\beta^{-2}$ queries therefore share one state. The price is that the errors are correlated.

\subparagraph*{One query from one state.}
Alice writes each bit into the sign of one amplitude. Her \emph{phase state} and its value for the string $0100$ are
\[
  \ket{\psi_x}=\frac1{\sqrt N}\sum_{u=0}^{N-1}(-1)^{x_u}\ket u ,
  \qquad
  \ket{\psi_{0100}}=\tfrac12(\ket0-\ket1+\ket2+\ket3).
\]
Here $\ket u$ is the basis state of position $u$, so the state takes $\lceil\log N\rceil$ qubits. Equal bits give equal signs, different bits opposite signs, as $\{2,3\}$ and $\{0,1\}$ show. Bob measures in the basis of normalized sums (``equal'') and differences (``different'') of $\ket u$ and $\ket v$, over the pairs $\{u,v\}$ of his matching. The squared overlap with $\ket{\psi_x}$ is $2/N$ for the correct verdict and zero for the other. So Bob learns a random pair with its correct verdict, and the state is gone.

\subparagraph*{One measurement for a whole batch.}\label{sec:collective}
For $g$ queries, Bob picks a center $u$ and reports $\{u,M_j(u)\}$ for every $j$, where $M_j(u)$ is the partner of $u$ in matching $j$. These pairs form a star. In the example of Section~\ref{sec:results}, center $1$ has partners $0$ and $3$, giving exactly the two pairs reported there. The measurement compares the amplitude at the center with all $g$ partners at once, so each partner gets only weight $1/\sqrt g$: every answer is weaker, but all come from one copy. The outcome $(u,b)$, with one verdict $b_j$ per query, has effect

%% file: sections/collective-decoding.tex
\[
 \ket{\xi_{u,b}}=\frac1{\sqrt2}\Bigl(\ket u+\frac1{\sqrt g}\sum_{j=1}^g(-1)^{b_j}\ket{M_j(u)}\Bigr),
 \qquad E_{u,b}=2^{-g}\,\ket{\xi_{u,b}}\bra{\xi_{u,b}}.
\]
These effects sum to the identity, even when partners coincide: averaging over verdicts removes the cross terms, and every matching permutes the positions.
\begin{proposition}[One phase state, several answers]\label{prop:collective}
For every input $x$ and all matchings, this measurement of $\ket{\psi_x}$ answers each query with bias $1/\sqrt g$, that is, correctly with probability $1/2+1/(2\sqrt g)$, and all $g$ queries correctly with probability $(1+\sqrt g)^2/2^{g+1}$.
\end{proposition}
\begin{proof}
Use the signs $\sigma_j$ of Section~\ref{sec:results} and the score $Z=\sum_j\sigma_j$, the number of correct answers minus the number of wrong ones. Factoring out the sign of $x_u$ from the overlap leaves $1+Z/\sqrt g$. For fixed $u$, each pattern of signs corresponds to exactly one verdict string $b$. Summing the outcome probabilities over $u$ gives a simple law for the signs: relative to $g$ independent fair signs, their probability is multiplied by
\[
   \frac{(1+Z/\sqrt g)^2}{2}
    =1+\frac1{\sqrt g}\sum_j\sigma_j+\frac1g\sum_{i<j}\sigma_i\sigma_j .
\]
Under fair signs a product has mean zero whenever any sign occurs an odd number of times. Multiplying the right side by $\sigma_j$ and averaging therefore gives $1/\sqrt g$. Setting $Z=g$ gives the stated joint success. The same calculation shows that the product of \emph{any three or more specified signs} has mean zero.
\end{proof}
In the example ($g=2$) each answer is right with probability about $0.85$, both about $0.73$.
\begin{proof}[Proof of Theorem~\ref{thm:law}(a)]
Divide the list into batches of at most $\lfloor\beta^{-2}\rfloor$ queries and send one copy per batch. Each answer then has bias at least $\beta$, and since $\lfloor\beta^{-2}\rfloor\ge\beta^{-2}/2$, at most $2\beta^2 k+1$ copies suffice.
\end{proof}
\subparagraph*{Good answers, useless combinations.}
For nine matchings the proposition gives bias $1/3$, as in the introduction: each verdict is correct with probability two thirds, six on average, but all nine only with probability $1/64$. Worse, the XOR of any three specified verdicts is correct only half the time. So good answers can combine into a useless one, and biases cannot simply be multiplied. Section~\ref{sec:fourier} develops a method that survives such correlations. Batching needs all queries in advance, but our lower bounds also hold for queries arriving one at a time.

%% file: sections/methodology.tex
\section{The parity method}\label{sec:fourier}
All our lower bounds follow one plan: turn Bob's answers into a guess of one parity, and show that a short message cannot help with parities that random queries rarely allow. We develop three tools for this plan from Section~\ref{sec:results}: rare parities, long tests and entropy. They hold however Bob's errors are correlated, as in Section~\ref{sec:model}. Each comes with its idea; Appendices~\ref{app:matrix} and~\ref{app:stars} hold the remaining proofs, and Sections~\ref{sec:many-edges}--\ref{sec:law} use only the summary at the end.

\subparagraph*{Tool 1: rare parities.}
The \emph{parity} of $x$ on a set of positions is the XOR of its bits, so a verdict is the parity of a pair. In the following game, $x$ is uniform and Bob receives an input $Y$ independent of $x$ that specifies the sets he may name (for us, the sets his matchings offer). After Alice's message he names an \emph{allowed} set and guesses its parity, or passes. Write $\pi_*$ for the largest probability, over $Y$, that any fixed set is allowed. His bias $\zeta$ is the probability of a right guess minus that of a wrong one; a pass counts as neither.
\begin{lemma}[Rare parities are expensive]\label{lem:dimension}
For uniform $x$ independent of $Y$, every one-way protocol in this game with $q$ qubits satisfies $|\zeta|\le2^q\sqrt{\pi_*}$, even with prior entanglement and public coins independent of $(x,Y)$.
\end{lemma}
For one uniform matching, a fixed pair is allowed with probability $1/(N-1)$ (Section~\ref{sec:results}); for $N=4$, $\{0,3\}$ lies in one of three matchings. A correct verdict on every input therefore needs at least $\tfrac12\log(N-1)$ qubits.

Why does rarity matter? For a classical message, the probability of each message value is a function of $x$; its correlations with the parities of $x$ are its Fourier coefficients. Parseval bounds their total squared mass, Bob can use each with probability at most $\pi_*$, and Cauchy--Schwarz bounds the bias by the usable mass. Appendix~\ref{app:matrix} covers quantum messages.

\subparagraph*{Combining answers into one parity.}
One verdict concerns only two positions, which the queries allow often. So we XOR several verdicts, which cancels each position occurring an even number of times (Figure~\ref{fig:cancel}). For a group $J$ of answers let $S(J)$ be the surviving positions, the vertices of odd degree in its edges. The XOR of the verdicts in $J$ guesses the parity on $S(J)$, and is right when $J$ has an even number of errors. In signs,
\begin{equation}\label{eq:xor-test}
 \sigma(J):=\prod_{j\in J}\sigma_j
 =(-1)^{\bigoplus_{j\in J}b_j}\chi_{S(J)}(x),
 \qquad \chi_S(x):=(-1)^{\bigoplus_{u\in S}x_u}.
\end{equation}
So every group of answers is a guess in the game. We call it a \emph{test} and $|J|$ its \emph{length}. In the example of Section~\ref{sec:results} the two answers share vertex $1$, so $S(J)=\{0,3\}$. Their verdicts XOR to $1$, which claims $x_0\ne x_3$. This is wrong, because exactly one of the two verdicts is wrong. On a triangle every position cancels, and the test reveals nothing.

It remains to bound how often the queries allow $S(J)$. A fixed set $U$ contains $\binom{|U|}{2}$ pairs, so under a hard distribution a union bound gives the chance that a query \emph{hits} $U$, that is, has a pair inside $U$. For any $a$ specified queries,
\begin{equation}\label{eq:multi-hit}
 \Pr[\text{all $a$ queries hit }U]
 \le \left(\frac{\binom{|U|}{2}}{N-1}\right)^a .
\end{equation}
For independent draws the probabilities multiply. Without replacement, each success only lowers the fraction of successful choices left.

\subparagraph*{Tool 2: long tests.}
From here on, in Lemmas~\ref{lem:signed} and~\ref{lem:forests} and the score estimates of Section~\ref{sec:law}, we use a hard distribution and assume $0<\eps<1/2$, $k\le N^{1/2-\eps}$ and $N^\eps\ge16$. A test of $w$ answers covers at most $2w$ positions. For the queries to allow it, $w$ of the $k$ queries must hit one set of $2w$ positions. By~\eqref{eq:multi-hit} and a union bound over the queries, this has probability at most $(2ek^2/(N-1))^w\le N^{-\eps w}$. So by Lemma~\ref{lem:dimension} a long test is nearly useless unless $q$ is of order $\eps w\log N$. Each canceled vertex enlarges the set that the queries must hit and weakens this bound, so good tests lose few vertices. Lemma~\ref{lem:signed} also lets Bob pick a test at random and flip its guess, as described by signed weights $\gamma_J$.
\begin{lemma}[Long tests are expensive]\label{lem:signed}
Let $w\ge1$ and $s_0\ge0$ be integers. For every pair $(Y,O)$ let $\gamma_J=\gamma_J(Y,O)$ be real weights on the sets $J$ of exactly $w$ answers in which at most $s_0$ vertices cancel, with $\sum_J|\gamma_J|\le1$. Then $|\E\sum_J\gamma_J\sigma(J)|\le2^qN^{s_0-\eps w/2}$. For such weights on the sets of at least $w$ answers, the bound is $2^{q+1}N^{s_0-\eps w/2}$.
\end{lemma}
Which tests lose few vertices? Not a triangle or a repeated edge. In a star of distinct edges, as in Section~\ref{sec:model}, each leaf occurs once, so only the center can cancel (Figure~\ref{fig:cancel}). The example is a star with center $1$ and two edges: the center cancels and both leaves survive. A \emph{star forest} consists of vertex-disjoint such stars; a single edge is a star with a fixed endpoint as center. Random queries rarely crowd many edges onto few vertices, so the reported graph is sparse and splits into few star forests.
\begin{lemma}[Star-forest decomposition]\label{lem:forests}
For every integer $a_0\ge1$ there is an event $B$, determined by the queries, with $\Pr[B]\le N^{-\eps a_0/2}$ such that outside $B$, for every output, one can delete fewer than $a_0$ answers so that the remaining reported edges split into at most $4/\eps$ star forests. The deletions and the split depend only on the reported edges, as Lemma~\ref{lem:signed} needs.
\end{lemma}

%% file: sections/star-tools.tex
\subparagraph*{Tool 3: entropy.}\label{sec:tools-entropy}
An answer that is right more often than not reveals part of a bit about $x$: with mean sign $t$, at least $t^2/(2\ln2)$ bits. A message of $q$ qubits reveals at most $2q$ bits, even with entanglement. So independent answers cost qubits in proportion to their number times their squared bias.

In detail, since Bob chooses his pairs after reading the message, we condition on his transcript $T=(Y,R,O)$, where $R$ denotes the public coins. Let $J$ be a group chosen from $T$ whose edge parity equations are linearly independent over the bits. Given $T$ and the pattern of errors on $J$, the input satisfies $|J|$ independent equations, leaving at most $2^{N-|J|}$ strings. An error whose conditional mean sign is $t_j=\E[\sigma_j\mid T]$ has binary entropy $h_2((1-t_j)/2)$. Subadditivity bounds the entropy of the whole error pattern by their sum. Since $x$ is uniform and independent of $(Y,R)$, for $\E|J|>0$ this gives
\begin{equation}\label{eq:independent-parities}
 2q\ge I(x:O\mid Y,R)\ge
 \E\sum_{j\in J}\left[1-h_2\left(\tfrac{1-t_j}{2}\right)\right]
 \ge \frac{(\E\sum_{j\in J}\sigma_j)^2}{2\ln2\,\E|J|}.
\end{equation}
The first bound allows shared entanglement~\cite{NS06}. For the last, $1-h_2((1-t)/2)\ge t^2/(2\ln2)$ by its second derivative and equality of value and slope at zero. Then apply Cauchy--Schwarz. Star forests supply independent equations, since every edge has its own leaf. In the example, $\{0,1\}$ and $\{1,3\}$ have the leaves $0$ and $3$, and each answer has mean sign $1/\sqrt2$ (Section~\ref{sec:model}), so on average each reveals at least $0.36$ bits. This gives a first bound, without the factor $\log N$ of Theorem~\ref{thm:law}(b).
\begin{proposition}[Entropy bound]\label{thm:entropy}
Under the hypotheses of Theorem~\ref{thm:law}(b), bias at least $\beta$ under a hard distribution costs $q\ge\eps^2\beta^2 k/80$ qubits, even with prior entanglement.
\end{proposition}
\begin{proof}
Take $a_0=1$ in Lemma~\ref{lem:forests}; here $N^\eps\ge64$. The excluded event has probability at most $N^{-\eps/2}\le\beta/8$. Discarding its answers leaves expected score at least $7\beta k/8$. Number the forests, padding with empty ones. Some fixed forest number therefore has expected score at least $7\eps\beta k/32$. Its edge equations are linearly independent because every edge has its own leaf. Applying~\eqref{eq:independent-parities} to this forest with $\E|J|\le k$ gives $2q\ge(7\eps\beta/32)^2k/(2\ln2)\ge\eps^2\beta^2 k/40$.
\end{proof}
\subparagraph*{Summary: the three tools.}\label{sec:tools}
Sections~\ref{sec:many-edges}--\ref{sec:law} use only the following.
\emph{Rare parities:} a parity guess with bias $\zeta$ on sets allowed with probability at most $\pi_*$ needs $2^q\ge|\zeta|/\sqrt{\pi_*}$ (Lemma~\ref{lem:dimension}). By~\eqref{eq:xor-test} every test is such a guess, and~\eqref{eq:multi-hit} bounds $\pi_*$.
\emph{Long tests:} under the assumptions before Lemma~\ref{lem:signed}, tests of at least $w$ answers with at most $s_0$ canceled vertices have bias at most $2^{q+1}N^{s_0-\eps w/2}$. Apart from a rare event and a few answers, the reported edges split into at most $4/\eps$ star forests, where only centers cancel (Lemmas~\ref{lem:signed} and~\ref{lem:forests}).
\emph{Entropy:} independent answers cost qubits in proportion to their number times their squared bias, without the factor $\log N$ (inequality~\eqref{eq:independent-parities} and Proposition~\ref{thm:entropy}).

%% file: sections/many-edges.tex
\section{Several pairs from one matching}\label{sec:many-edges}\label{app:many-edges}
This section proves Theorem~\ref{thm:many-edges}: reporting $m$ different pairs of one matching $M$ with verdicts costs about $\log(N/m)$ qubits per pair, $\Theta(m\log(N/m))$ in total. It is the simplest case of the parity method. Pairs of one matching share no position, so nothing cancels and any $a$ answers form a test on exactly $2a$ positions. In the example of Section~\ref{sec:results}, the right verdicts on both pairs of $M_1$, ``$\{0,1\}$, different'' and ``$\{2,3\}$, equal'', XOR to $1$, the parity of all of $x$.

\subparagraph*{Upper bound: collect and compress.}
Each copy of the phase state of Section~\ref{sec:model} gives Bob a random pair of $M$ with its correct verdict, so Bob measures copies until he has $m$ different pairs. In the example, each copy gives ``$\{0,1\}$, different'' or ``$\{2,3\}$, equal'', each with probability $1/2$. For $m>N/4$ Alice sends all $N<4m$ bits. Otherwise, until $m$ pairs have appeared, over half the pairs of $M$ are new, so each copy yields a new one with probability above $1/2$. Hence $2m$ copies suffice on average, and $6m$ with probability $2/3$ by Markov's inequality; if not, Bob answers arbitrarily. All his verdicts are right, meeting both versions. The copies compress well, as their order carries no information: they lie in the symmetric subspace, whose dimension is the number of multisets of $6m$ positions. Its logarithm is at most $6m\log(e(1+N/(6m)))=O(m\log(N/m))$, and Alice maps the state onto that many qubits; Bob maps back.

\subparagraph*{Lower bound: two costs.}
First, answers that are right more often than not reveal information about $x$, so $m$ independent answers need order $m$ qubits (Tool~3, entropy). Second, a long test names many positions that $M$ must pair among themselves, which a random matching rarely does: it pairs $2a$ fixed positions among themselves with probability at most $(2a/N)^a$. Each named pair is thus rare, though less so the more pairs Bob names, and Tool~1 (rare parities) charges about $\tfrac12\log(N/m)$ qubits per pair rather than $\tfrac12\log N$. The obstacle is that one wrong answer flips the XOR of all answers. Bob therefore keeps each answer with probability $1/4$ and tests only those. A right answer then never hurts, and a wrong one flips the test only when kept, so it halves the mean sign instead of reversing it. In the example, if the verdict on $\{2,3\}$ were wrong, the XOR of both verdicts would be wrong, but the random test would still have mean sign $1-2\cdot\frac14=\frac12$.

\begin{proof}[Proof of the lower bound in Theorem~\ref{thm:many-edges}]
We may assume the average version with uniform $x$ and $M$. Then the expected score is at least $m/3$.

\emph{Entropy.} Disjoint pairs give linearly independent equations, so~\eqref{eq:independent-parities} with all answers gives $q\ge(m/3)^2/(4m\ln2)=m/(36\ln2)$. This settles $m>N/4$, where $\log(N/m)<2$.

\emph{A random test.} Let $m\le N/4$. Given $r$ wrong answers, the XOR of the kept verdicts has mean sign $(1-2\cdot\frac14)^r=2^{-r}$. As $\E r\le m/3$, Jensen's inequality gives bias at least $2^{-m/3}$. A short test is allowed too often, so Bob passes if he kept fewer than $\alpha m$ answers, for a small absolute constant $\alpha>0$. Let $X$ count the kept answers. For $0<t<1$, Markov's inequality applied to $t^X$ gives $\Pr[X<\alpha m]\le[t^{-\alpha}(3/4+t/4)]^m$. As $3/4<2^{-1/3}$, small $t$ and then small $\alpha$ make the base $\rho\,2^{-1/3}$ with $\rho<1$, so passing leaves bias at least $(1-\rho)2^{-m/3}$.

\emph{Rare sets.} Bob names a union of $a$ pairs of $M$, with $\alpha m\le a\le m$, so $M$ must pair its $2a$ positions among themselves. Expose partners one at a time: after $j$ such pairs, the next partner stays inside with probability $(2a-2j-1)/(N-2j-1)\le2m/N$. So $\pi_*\le(2m/N)^{\alpha m}$, and Lemma~\ref{lem:dimension} gives $(1-\rho)2^{-m/3}\le2^q(2m/N)^{\alpha m/2}$, that is, $q\ge(\alpha m/2)\log(N/(2m))-O(m)$. Since $\log(N/(2m))\ge\tfrac12\log(N/m)$ here and $q=\Omega(m)$, we get $q=\Omega(m\log(N/m))$.
\end{proof}

%% file: sections/evaluation.tex
\section{When every answer must be right}\label{sec:joint}
This section proves Theorem~\ref{thm:joint} on the joint success $p$, the chance that all $k$ answers are right: joint success two thirds costs order $\sqrt N$ qubits once $k$ is of order $\sqrt N$, and a small fraction of $k\log N$ qubits makes $p$ exponentially small in $k$. Demanding every answer helps the lower bound: when all answers are right, so is the XOR of \emph{any} group of them. Bob may therefore pick a group only for the positions it keeps, even though his pairs may share endpoints, unlike in Section~\ref{sec:many-edges}. Part~(a) uses Tool~1 (rare parities, Lemma~\ref{lem:dimension}) with the hit bound~\eqref{eq:multi-hit}; part~(b) uses Tool~2 (long tests and star forests, Lemmas~\ref{lem:signed} and~\ref{lem:forests}).

\subparagraph*{Part (a): one test that loses no position.}
A position survives the XOR of a group exactly when it lies on an odd number of the group's pairs (Figure~\ref{fig:cancel}). So Bob wants a large group in which every endpoint has odd degree. In the example of Section~\ref{sec:results}, the pairs $\{0,1\}$ and $\{1,3\}$ meet at vertex~$1$, which cancels if both are taken, while each pair alone keeps both endpoints. In general, the odd edge-coloring theorem~\cite{LPS15} splits the edges of any loopless graph, even with repeated edges, into at most six classes such that every vertex has odd degree in each class that touches it. The largest class has at least $k/6$ answers and keeps every endpoint.

\begin{proof}[Proof of Theorem~\ref{thm:joint}(a)]
Apply the theorem to the reported pairs, reusing colors across components. Bob guesses the parity of the endpoint set $S$ of the largest class, breaking ties by a fixed rule. The guess is right whenever all answers are, so its bias is at least $p-(1-p)\ge1/3$. Bob can name a fixed set $S$ only if at least $w=\max\{\lceil k/6\rceil,\lceil|S|/2\rceil\}$ queries hit it: the class has at least $k/6$ pairs, one per query, and needs at least $|S|/2$ pairs to touch every vertex of $S$. For $w>k$ this is impossible. Otherwise~\eqref{eq:multi-hit} and a union bound over $w$ of the $k$ queries give, with $t=2ek^2/(N-1)\le1$,
\[
 \Pr[\text{Bob can name }S]\le\binom kw
 \left(\frac{\binom{2w}{2}}{N-1}\right)^w
 \le\left(\frac{2ekw}{N-1}\right)^w\le t^{k/6}.
\]
Lemma~\ref{lem:dimension} now yields $1/3\le2^q t^{k/12}$, which is the claimed bound: each answer costs about $\frac1{12}\log(N/k^2)$ qubits. At $k_0=\lfloor0.3\sqrt N\rfloor$, $t$ stays bounded below one, so the cost is $\Omega(\sqrt N)$. More queries cannot be cheaper: given $k_0$ queries, Bob draws the others himself from their conditional distribution, runs the longer protocol and keeps the first $k_0$ answers.
\end{proof}

\subparagraph*{Part (b): a random test.}
For small $p$ one fixed test no longer works: it is right whenever all answers are right, but may be wrong otherwise, so its bias is guaranteed positive only for $p>1/2$. A random test repairs this~\cite{BARW08}. Bob groups his answers into blocks and includes each block by an independent fair coin. If some block has an odd number of errors, including it flips the test, so the test is right and wrong equally often. If every block has an even number of errors, the test is right. Thus the mean sign of the random test is never negative and at least $p$. In the example, the wrong verdict on $\{1,3\}$ gives the four possible tests the signs $+1,+1,-1,-1$, so the mean sign is $0$; with both verdicts right it would be $1$.

The blocks come from a large star forest (Lemma~\ref{lem:forests}). A small star forms one block, minus one edge if it has an even number, so its center survives too (Figure~\ref{fig:cancel}(c)). A large star is split into single edges; only its center can then cancel, and large stars are few, as each has many edges. With small blocks, the number of kept answers concentrates. Short tests, which the queries often allow, are thus exponentially unlikely, and long tests have exponentially small bias by Lemma~\ref{lem:signed}. So for large $N$, $q\le(\eps^2/1024)k\log N$ forces $p\le e^{-\eps^3k/2^{19}}$ (Appendix~\ref{app:joint-tail}).

%% file: sections/accuracy-law.tex
\section{When only average accuracy is known}\label{sec:law}
This section proves the main lower bound, Theorem~\ref{thm:law}(b), and deduces part~(c): bias $\beta$ costs order $\beta^2k\log N$ qubits up to logarithmic factors, so the batching protocol of Section~\ref{sec:model} is essentially optimal. It is the hardest case. Section~\ref{sec:joint} could rely on the event that all answers are right, on which every group gives a right test. With average accuracy alone, no single group need give a good test: in Section~\ref{sec:model}, nine answers are each right two thirds of the time, yet the XOR of any three specified verdicts is right only half the time. We therefore turn the score of each star into a weighted combination of tests and show that long tests must carry its advantage. We use Tool~2 (long tests and star forests, Lemmas~\ref{lem:signed} and~\ref{lem:forests}) under the assumptions stated before Lemma~\ref{lem:signed}, and for small $N$ Tool~3 (Proposition~\ref{thm:entropy}).

\subparagraph*{Step 1: from a star's score to odd tests.}
Give each star $s$ its score $Z_s$, the number of its right answers minus the number of wrong ones; only the analysis uses it, not Bob. In the example, the star with center $1$ has one right and one wrong answer, so its score is $0$. A high total score must come from stars whose scores have some typical size, so we look at one range of magnitudes at a time. For a star of $n$ answers, the \emph{score-range function} equals $Z/(2c)$ when $c\le|Z|<2c$ and zero otherwise. It counts negative scores as well as positive ones, since large positive scores alone would reward lucky guesses.

Reversing all verdicts reverses the value of this function, so it is \emph{odd}. This matters because any function of the signs is a sum of products of signs, each a test on the star by~\eqref{eq:xor-test}, and an odd function uses only products of odd length. An odd number of answers from a star keeps its center as well as its leaves (Figure~\ref{fig:cancel}(c)), so these tests lose no position. In the example, with $c=2$ the score-range function is $(\sigma_1+\sigma_2)/4$, a sum of two single answers; it is $0$ for Bob's verdicts and would be $1/2$ if both were right.

The \emph{mass} $\ell_r(f)$ of level $r$ is the sum of absolute coefficients of products of length $r$. Coefficients are computed under \emph{fair signs}, independent and uniform, but the expansion holds for \emph{every} sign pattern. If fair signs rarely reach the range, short products have little mass.
\begin{lemma}[Few short tests in a score range]\label{lem:shell}
Let $1\le c\le n$ be integers and $0<\eta\le1$. For the score-range function $g$ above, $\ell_r(g)\le n^{r/2}$ at every level. The levels $1\le r\le c^2/(8n\ln(2c/\eta))$ have total mass at most $\eta$.
\end{lemma}
Indeed, each coefficient is the correlation of a product with $g$ under fair signs, and fair signs rarely reach $|Z|\ge c$ when $c^2$ is much larger than $n$. Appendix~\ref{app:product} gives the proof.

\subparagraph*{Step 2: many stars together.}
One star need not pass a long test, so we combine many \emph{groups} of similar size: stars, or pieces of large stars. For each group we delete the short products from its score-range function, which carry little mass by Lemma~\ref{lem:shell}, and multiply, over the groups, factors of one plus a small multiple of what remains. Like compound interest, the factors' small mean advantages multiply into a measurable gain. Expanding the product gives a weighted combination of tests, each taking an odd number of answers from every group it uses. Terms that use few groups are too small to explain the gain. Every other term is a long test, which Lemma~\ref{lem:signed} makes expensive (Appendix~\ref{app:product}).
\begin{proposition}[A class of stars forces long tests]\label{prop:class}
For integers $d\ge c\ge1$ and $s_0\ge0$, suppose the queries and outputs determine disjoint groups of $d$ to $2d-1$ answers. Whenever we take an odd number from each of some groups, at most $s_0$ vertices cancel. Let $\bar Z>0$ be the expected sum of the group scores in the range $c\le |Z_s|<2c$. Put $\delta=\bar Z d/(2ck)$ and $L=\ln(32c/\delta)$. If $N^{\eps/32}\ge16d/\delta^2$, then
\[
 q \ \ge\ \left(\frac{\eps}{16}\frac{\bar Z^2}{2^{11}kL^2}-s_0\right)\log N .
\]
\end{proposition}
Up to logarithms the bound grows like $\bar Z^2/k$; this square of the advantage gives $\beta^2k$.

\begin{proof}[Proof of Theorem~\ref{thm:law}(b) and (c)]
The hypothesis $\beta\ge8N^{-\eps/2}$ ensures $N^\eps\ge64$. Let $\theta=\log(4/(\eps\beta))$ and choose a size cutoff $D=\lceil C\eps^{-3}\beta^{-2}\theta^6\rceil$ with $C$ an absolute constant. If $\log N<C\theta/\eps$, Proposition~\ref{thm:entropy} already gives the claimed cost. Otherwise use the star forests of Lemma~\ref{lem:forests} with $a_0=1$; the excluded event costs at most $\beta k/8$ in expected score.

Cut any star with at least $D$ edges into groups of $D$ to $2D-1$ edges sharing its center. Leaves stay intact, and only the centers of cut stars can cancel, at most $k/D$ of them. In each forest, sort the groups by size $[d,2d)$ and their nonzero score magnitudes by $[c,2c)$, with $d$ and $c$ powers of two. There are at most $\Gamma=(4/\eps)(\log D+2)^2$ choices of forest and ranges, so some fixed choice contributes expected score $\bar Z\ge7\beta k/(8\Gamma)$. Apply Proposition~\ref{prop:class} to \emph{all} groups in its forest and size range; the score range enters through the function being averaged, and group membership depends only on the reported edges, as Lemma~\ref{lem:signed} requires.

The cutoff $D$ keeps $s_0\le k/D$ below half the positive term of Proposition~\ref{prop:class}. The parameter check in Appendix~\ref{app:calibration} gives $q\ge c_0\eps^3\beta^2 k\log N/\theta^6$ with an absolute $c_0>0$. Fixing $\eps$ and $\beta$ and taking $N$ large gives part~(c) together with part~(a).
\end{proof}
\noindent Some bound on $k$ near $\sqrt N$ is needed, as the next section shows.

%% file: sections/conclusion.tex
\section{Near the square-root boundary}\label{sec:limits}
Theorems~\ref{thm:law}(b) and~\ref{thm:joint} need $k$ of order at most $\sqrt N$. This section shows that the square root is a real boundary: beyond it, a message of about $\sqrt N$ bits serves any number of matchings. The reason is the birthday paradox: each new position of a random sample may be the partner of an earlier one, so once $\ell$ is a few times $\sqrt N$, a sample of $\ell$ positions likely contains a pair of any fixed matching. Unlike a phase state, which is gone after one measurement (Section~\ref{sec:model}), the sampled bits are not used up: they answer every matching that hits the sample, that is, has a pair inside it (Section~\ref{sec:fourier}). In the example of Section~\ref{sec:results}, Alice sends $x_0x_1x_2=010$. Both $M_1$ and $M_2$ have a pair inside $\{0,1,2\}$, so Bob answers ``$\{0,1\}$, different'' and ``$\{0,2\}$, equal'', both right. We extend the sampling protocol of~\cite[Lemma~12]{GJM25} by sending phase states for the matchings that miss the sample.
\begin{proposition}[Sampling protocols]\label{prop:hybrid}
Let $1\le\ell\le N/2$ and $\eta=e^{-\ell(\ell-1)/(2N)}$. With public coins and without entanglement, on every input and for all matchings, (a)~$\ell$ input bits and $\min\{k,\lfloor6k\eta\rfloor\}$ phase states, of $\lceil\log N\rceil$ qubits each, achieve joint success at least $5/6$, and (b)~$\ell$ input bits alone give every answer bias at least $1-\eta$.
\end{proposition}
\begin{proof}
Alice sends the bits at $\ell$ uniform positions, sampled without replacement. If a matching does not hit the first $i$ positions, their $i$ partners are distinct and not yet sampled, so the next position avoids them with probability $1-i/(N-i)\le e^{-i/N}$. Multiplying over $i<\ell$, it misses the sample with probability at most $\eta$.

Bob answers each matching that hits the sample exactly, from two sampled bits. Guessing a fair bit on a miss gives part~(b): each answer is right with probability at least $1-\eta/2$. For part~(a) he measures a fresh copy for each miss. The expected number of misses is at most $k\eta$, however they depend on each other. By Markov's inequality the chance of needing more than $\lfloor6k\eta\rfloor$ copies is at most $1/6$, and $k$ copies always suffice.
\end{proof}

How large should the sample be? Large enough that the copies for the misses cost no more than order $\sqrt N$ qubits. Let $u=2+k\lceil\log N\rceil/\sqrt N$ compare the cost of $k$ copies with $\sqrt N$. Sampling $1+\lceil\sqrt{2N\ln u}\rceil$ bits makes $\eta\le1/u$, so the copies cost at most $6\sqrt N$ qubits. If the sample exceeds $N/2$, Alice sends $N/2+1$ fixed bits, which contain a pair of every matching. She can also send all $N$ bits or $k$ copies. Thus joint success at least $5/6$ costs $O(\min\{N,k\log N,\sqrt{N\log u}\})$. This is already $o(k\log N)$ slightly below the square root, for instance at $k=\lfloor\sqrt N/(\ln N)^{1/4}\rfloor$. For $k\ge0.3\sqrt N$, Theorem~\ref{thm:joint}(a) shows that order $\sqrt N$ qubits are needed, so this cost is tight up to the factor $\sqrt{\log u}$.

For average bias $0<\beta<1$ no copies are needed: by part~(b), sampling alone suffices when $\ell(\ell-1)\ge2N\ln(1/(1-\beta))$, with the same cutoff. At fixed bias this costs order $\sqrt N$ bits for any number of matchings, while Theorem~\ref{thm:law}(c) charges order $k\log N$ qubits for $k\le N^{1/2-\eps}$. So the direct sum holds while $k$ stays somewhat below $\sqrt N$ and fails once $k\log N\gg\sqrt N$. Classically this is optimal: one matching needs $\Omega(\beta\sqrt N)$ bits~\cite[Lemma~5.12]{Voronova26}.

\section{Conclusion and open questions}\label{sec:conclusion}
Hidden Matching shows that a quantum message can be exponentially shorter than any classical one, but the message is used up when Bob reads it. We asked what this costs when Bob must answer $k$ matchings from one message, the question of Gilboa, Jain and McClean~\cite{GJM25}. Below the square root the answer is a direct sum. For $k\le N^{1/2-\eps}$, any fixed average accuracy above one half costs order $k\log N$ qubits, as much as separate messages, even with shared entanglement (Theorem~\ref{thm:law}). This improves the earlier bound of order $\sqrt k$~\cite{GJM25} and extends the linear bounds of~\cite{Voronova26}, which assume no entanglement and either all answers right or matchings arriving one at a time. One message cannot do the work of many, even if six of nine answers are right on average. Reuse pays only near random guessing, where batching is optimal up to logarithmic factors.

The reason is that verdicts are parities, and a short message cannot help predict the parity of a set that random matchings rarely offer. In the running example, two answers meeting at position~$1$ claim the parity of $\{0,3\}$, which neither of Bob's matchings offers. Stars keep such claims informative even when Bob's errors are correlated. The same method bounds joint success (Theorem~\ref{thm:joint}) and gives the tight cost of $m$ pairs of one matching (Theorem~\ref{thm:many-edges}).

The exponential advantage of Hidden Matching is thus an advantage for one use. Without entanglement and at fixed accuracy, about $\sqrt N$ classical bits are needed for one matching and suffice for any number, since sampled bits are not used up (Section~\ref{sec:limits}). Quantum messages cost order $k\log N$, so their advantage shrinks in proportion to $k$, at least up to $N^{1/2-\eps}$, and is gone once $k\log N$ exceeds order $\sqrt N$. This picture leaves three questions.
\begin{itemize}
\item \emph{Small advantages.} Batching is optimal up to factors polylogarithmic in $1/\beta$. Is it optimal up to a constant as $\beta$ shrinks?
\item \emph{The last stretch.} Our lower bound stops at $N^{1/2-\eps}$, while sampling does not beat separate messages below order $\sqrt N/\log N$. Does the direct sum hold, and the advantage shrink in proportion to $k$, all the way to $\sqrt N/\log N$?
\item \emph{Every answer right.} At $k=\lfloor\sqrt N\rfloor$, joint success two thirds needs $\Omega(\sqrt N)$ qubits even with entanglement, and sampling with copies for the misses uses $O(\sqrt{N\log\log N})$. Does order $\sqrt N$ suffice?
\end{itemize}
A quantum message can be exponentially short, but below $\sqrt N$ it cannot be reused for free.

%% file: sections/ai-methodology.tex
\subparagraph*{Acknowledgments.}
Claude Opus 5.5 (Anthropic) assisted with manuscript preparation, checks of derivations and references, and simulation and plotting code. \AIresponsible{} reviewed the outputs and takes responsibility for the final content.

%% file: sections/technical-proofs.tex
This appendix completes the proofs of Sections~\ref{sec:fourier}, \ref{sec:joint} and~\ref{sec:law}, in that order and in their terms: Lemma~\ref{lem:dimension} (\ref{app:matrix}), Lemmas~\ref{lem:signed} and~\ref{lem:forests} (\ref{app:stars}), Theorem~\ref{thm:joint}(b) (\ref{app:joint-tail}), Lemma~\ref{lem:shell} and Proposition~\ref{prop:class} (\ref{app:product}), and the constants for Theorem~\ref{thm:law}(b) (\ref{app:calibration}).
\subsection{The parity bound with shared entanglement}\label{app:matrix}
\begin{proof}[Proof of Lemma~\ref{lem:dimension}]
Teleportation~\cite{BBCJPW93} replaces Alice's message by one of $4^q$ classical outcomes $\mu$. Let $\omega$ be the shared state including public coins, $A_{x,\mu}$ Alice's measurement effects, and $E_{\mu,S,b}$ Bob's effects given his input $Y$. On a disallowed set $E_{\mu,S,b}=0$. The joint outcome probability is $\Tr[\omega(A_{x,\mu}\otimes E_{\mu,S,b})]$.

Write $H_{\mu,S}=\E_x[\chi_S(x)A_{x,\mu}]$. The matrix-valued Parseval identity~\cite{BARW08} gives $\sum_{\mu,S}H_{\mu,S}^2=\E_x\sum_\mu A_{x,\mu}^2\preceq I$, since $0\preceq A_{x,\mu}\preceq I$ and the effects sum to $I$. Averaging over $Y$ gives $\E\sum_b E_{\mu,S,b}\preceq\pi_* I$, because the sum vanishes unless $S$ is allowed. As $H_{\mu,S}$ and $\omega$ are independent of $Y$, Cauchy--Schwarz now gives
\begin{equation}\label{eq:trace-cs}
 |\zeta|^2\le
 \Bigl(\E\sum_{\mu,S,b}\Tr[\omega(H_{\mu,S}^2\otimes E_{\mu,S,b})]\Bigr)
 \Bigl(\E\sum_{\mu,S,b}\Tr[\omega(I\otimes E_{\mu,S,b})]\Bigr)
 \le\pi_*\,4^q .
\end{equation}
Here Cauchy--Schwarz pairs $H_{\mu,S}\otimes\sqrt{E_{\mu,S,b}}$ with $(-1)^b I\otimes\sqrt{E_{\mu,S,b}}$ in the $\omega$-weighted trace inner product, averaged over $Y$ and summed over outcomes. The first factor uses Parseval and the bound by $\pi_*$; the second uses $\sum_{S,b}E_{\mu,S,b}\preceq I$ for each $\mu$.
\end{proof}

\subsection{Long tests and star forests}\label{app:stars}
\begin{proof}[Proof of Lemma~\ref{lem:signed}]
Given $Y,O$, choose $J$ with probability $|\gamma_J|$ and pass with the remaining probability. Guess the XOR of its verdicts, flipped if $\gamma_J<0$. By~\eqref{eq:xor-test} this has exactly the stated bias.

Consider a test $J$ of $w\le k$ answers. Its endpoints comprise the surviving set $S(J)$ plus at most $s_0$ canceled vertices. A fixed $S$ is therefore allowed only if we can add at most $s_0$ vertices and find a set of size at most $2w$ hit by $w$ queries. There are at most $(N+1)^{s_0}\le N^{2s_0}$ ways to add vertices. By~\eqref{eq:multi-hit} the probability is at most
\[
 N^{2s_0}\binom kw\left(\frac{\binom{2w}{2}}{N-1}\right)^w
 \le N^{2s_0}\left(\frac{2ek^2}{N-1}\right)^w
 \le N^{2s_0-\eps w}.
\]
Indeed $\binom kw\le(ek/w)^w$, $w\le k$ and $4e\le N^\eps$. Lemma~\ref{lem:dimension} gives the first bound. For lengths at least $w$, sum over lengths (none exceed $k$): successive bounds shrink by $N^{-\eps/2}\le1/4$.
\end{proof}
\begin{proof}[Proof of Lemma~\ref{lem:forests}]
Count repeated edges separately. First rule out the following event $B$: some $a\ge a_0$ queries all hit one set of at most $\eps a$ vertices. Enlarge the set to $\lfloor\eps a\rfloor$ vertices. A union bound over the set and the queries, using~\eqref{eq:multi-hit}, gives
\[
 \Pr[B]\le\sum_{a=a_0}^k N^{\eps a}
   \left(\frac{ek}{a}\frac{\eps^2a^2}{N}\right)^a
 \le\sum_{a\ge a_0}N^{-\eps a}\le N^{-\eps a_0/2}.
\]
Here $ka\le N^{1-2\eps}$, $e\eps^2<1$ and $N^\eps\ge16$.

Now fix the reported edges outside $B$. For a vertex set $U$ let $m(U)$ count the edges inside $U$. Delete the edges inside a set $U_0$ maximizing the excess $m(U)-|U|/\eps$. The empty set has excess zero, so $|U_0|\le\eps m(U_0)$. Thus fewer than $a_0$ edges are deleted, since otherwise $B$ would occur. Every remaining set $V$ spans at most $|V|/\eps$ edges: those edges are counted by $m(U_0\cup V)-m(U_0)$, which is at most $|V|/\eps$ by maximality.

Repeatedly remove a vertex of degree at most $2/\eps$, which exists by this density bound. Direct its edges toward the remaining vertices and give its outgoing edges distinct numbers from $1$ to $\lfloor2/\eps\rfloor$. For a fixed number, each vertex has at most one outgoing edge and all edges point forward, so they form trees directed toward their roots. In any one tree, take the edges whose heads are at even depth. Each tail occurs only once and has odd depth, so those edges form disjoint stars. Odd depth gives a second forest. This uses at most $4/\eps$ forests overall. Fixed tie-breaking makes the choices depend only on the edges.
\end{proof}

\subsection{The tail bound for a random test}\label{app:joint-tail}
\begin{proof}[Proof of Theorem~\ref{thm:joint}(b)]
Take $N^\eps\ge16$ and $a_0=\lceil k/2\rceil$ in Lemma~\ref{lem:forests}. Outside $B$, of probability at most $N^{-\eps k/4}$, some forest contains at least $\eps k/8$ edges. Removing one edge per even-sized star leaves a set $F$ with $|F|\ge\eps k/16$. Split stars of size at least $D=\lceil1024/\eps^2\rceil$ into single edges, leaving other stars intact. Only centers of split stars can cancel, at most $s_0=\lfloor k/D\rfloor$. Given the answers, the mean sign of the random test is $\prod_K(1+\sigma(K))/2$ over blocks $K$. This is nonnegative, and equals one whenever all answers are correct.

The sum of squared block sizes is at most $D|F|$. The mean number kept is $|F|/2$, so Hoeffding bounds the probability of keeping fewer than $|F|/4$ answers by $e^{-|F|/(8D)}\le e^{-\eps^3k/2^{18}}$. Longer tests contain at least $\eps k/64$ answers. Their weights, including the indicator that $B$ does not occur, depend only on $Y,O$ and sum to at most one. Lemma~\ref{lem:signed} bounds their contribution by $2^{q+1}N^{s_0-\eps^2k/128}\le2N^{-\eps^2k/256}$. Adding these three bounds gives
\[
 p\le\bigl(N^{-\eps/4}+e^{-\eps^3/2^{18}}+2N^{-\eps^2/256}\bigr)^k
 \le e^{-\eps^3 k/2^{19}}
\]
for sufficiently large $N$ depending on $\eps$, since the middle base tends to $e^{-\eps^3/2^{18}}$.
\end{proof}

\subsection{Extracting long tests from star scores}\label{app:product}
\begin{proof}[Proof of Lemma~\ref{lem:shell}]
The coefficient of a product is its correlation with $g$ under fair signs. Their squares sum to $\E g^2$ by Parseval. Since $|g|\le1$ and level $r$ has at most $n^r$ terms, Cauchy--Schwarz gives the first claim. Also $g$ vanishes unless $|Z|\ge c$. Hoeffding's inequality under fair signs then gives
\begin{equation}\label{eq:shell-level}
 \ell_r(g)\le n^{r/2}\sqrt{\E g^2}\le\sqrt2\,n^{r/2}e^{-c^2/(4n)} .
\end{equation}
Set $L=\ln(2c/\eta)$. If an integer $r$ lies in the stated range then $c^2\ge8nL>n$ and $n^{r/2}\le c^r\le e^{rL}\le e^{c^2/(8n)}$. Thus~\eqref{eq:shell-level} is at most $\sqrt2 e^{-c^2/(8n)}\le\sqrt2 e^{-L}<\eta/c$. There are at most $c$ such levels since $c\le n$ and $8L>1$.
\end{proof}
\begin{proof}[Proof of Proposition~\ref{prop:class}]
There are at most $\nu=k/d$ groups and $\delta=\bar Z/(2c\nu)<1$. Write $g_s$ for the score-range function on group $s$. In $\delta g_s/4$ delete every level below $r_0=\lceil c^2/(16dL)\rceil$, calling the result $\varphi_s$. The constant coefficient vanishes by oddness. Since $|s|<2d$, Lemma~\ref{lem:shell} with $\eta=\delta/16$ bounds the deleted mass by $\delta^2/64$. Consequently
\[
 |\varphi_s-\delta g_s/4|\le\delta^2/64,\qquad
 |\varphi_s|\le17\delta/64,\qquad
 \ell_r(\varphi_s)\le(\delta/4)(2d)^{r/2}.
\]
All remaining terms have odd length at least $r_0$.

\emph{The scores force a gain.} Put $\Phi=\prod_s(1+\varphi_s)$ and $G=\nu\delta^2/8$. Using $\ln(1+t)\ge t-t^2$ for $|t|\le1/2$ and $1/64+(17/64)^2<1/8$ gives $\ln\Phi\ge(\delta/4)\sum_s g_s-G$. The expected sum of the $g_s$ is $\bar Z/(2c)=\nu\delta$. Hence $\E\ln\Phi\ge G$ and $\E\Phi\ge e^G$.

\emph{Few groups cannot supply that gain.} Expand the product by subsets of groups. Put $h=\lceil G/(4L)\rceil$, and let $\Phi_+$ collect the terms using at least $h$ groups. With $a=\delta/32$, the absolute sum of the remaining terms is bounded by
\[
 a^{-(h-1)}\prod_s(1+a|\varphi_s|)
 \le \exp\bigl((h-1)L+a\nu\delta\bigr)\le e^{G/2}.
\]
Indeed $\ln(1/a)\le L$ and $a\nu\delta=G/4$. Thus $\E\Phi_+\ge e^G-e^{G/2}\ge G/2\ge\delta^2/16$, since $\nu\ge1$.

\emph{Count the remaining tests by length.} A term using $i\ge h$ groups has length $r\ge ir_0$. Order the selected groups by their labels. For fixed lengths in that order, the bound on $\ell_r(\varphi_s)$ gives total absolute coefficient at most $(\delta/4)^i(2d)^{r/2}$ per choice of groups. There are at most $\binom{\lfloor\nu\rfloor}{i}$ such choices. Since $h\ge\nu\delta^2/(32L)$,
\[
 \binom{\lfloor\nu\rfloor}{i}(\delta/4)^i
 \le (e\nu\delta/(4i))^i\le(8eL/\delta)^r .
\]
There are at most $2^{r-1}$ ordered compositions of $r$ over all $i$ (choose cuts between $r$ units). Thus the mass at level $r$ is at most $K^r$, where $K=16e\sqrt{2d}\,L/\delta$. The coefficients depend only on queries and outputs. The mass bound is uniform, and odd lengths leave at most $s_0$ canceled vertices.

Set $H=16d/\delta^2\le N^{\eps/32}$. As $L=\ln(32c/\delta)\le32d/\delta$, we have $K\le H^3$ for $d\ge1$ and $\delta\le1$. Use Lemma~\ref{lem:signed} on each level, dividing the coefficients by $K^r$. With $R=hr_0\ge1$ the result is
\[
 |\E\Phi_+|\le 2^qN^{s_0}\sum_{r\ge R}(K N^{-\eps/2})^r
 \le 2^q N^{s_0-\eps R/8}.
\]
Indeed the ratio is at most $N^{-13\eps/32}$ and $N^{\eps/32}\ge16$, so the geometric sum is at most $2N^{-13\eps R/32}\le N^{-\eps R/8}$. Comparing with the gain and using $\delta^2/16\ge N^{-\eps/32}$ gives $q\ge(\eps R/16-s_0)\log N$. Finally,
$R\ge[c^2/(16dL)] [\nu\delta^2/(32L)]=\bar Z^2/(2^{11}kL^2)$, as required.
\end{proof}

\subsection{Choosing the cutoff in Theorem~\ref{thm:law}(b)}\label{app:calibration}
Since $c\le d$ and $\bar Z\ge7\beta k/(8\Gamma)$, we have $\delta\ge7\beta/(16\Gamma)$. From $D\le2C\eps^{-3}\beta^{-2}\theta^6$ and $\theta>3$ we obtain $\log D=O((1+\log C)\theta)$. The same bound holds for $L$ and $\log(16d/\delta^2)$ since $d<2D$, $\Gamma=(4/\eps)(\log D+2)^2$ and $1/\delta\le3\Gamma/\beta$. All constants in these estimates are absolute. Consequently, writing $w=\bar Z^2/(2^{11}kL^2)$, the bound on $\bar Z$ gives
\[
 w\ge \frac{49\beta^2 k}{2^{17}\Gamma^2 L^2}
 \ge \frac{c_1\eps^2\beta^2 k}{(1+\log C)^6\theta^6}
\]
for an absolute constant $c_1>0$. Choose $C$ large enough that $c_1C\ge32(1+\log C)^6$ and $\log(16d/\delta^2)\le C\theta/32$. Then $\log N\ge C\theta/\eps$ ensures the size hypothesis of Proposition~\ref{prop:class}, while $k/D\le\eps w/32$. The proposition gives $q\ge(\eps w/32)\log N\ge\eps^3\beta^2 k\log N/(C\theta^6)$. When $\log N<C\theta/\eps$, the entropy bound $q\ge\eps^2\beta^2 k/80$ suffices with $c_0=1/(80C)$.